\documentclass[aps,prl,reprint,superscriptaddress,floatfix,longbibliography]{revtex4-2}

\usepackage{amsmath,amssymb,bm}
\usepackage{graphicx}
\usepackage{microtype}
\usepackage{xcolor}
\usepackage[normalem]{ulem}
\usepackage[T1]{fontenc}
\usepackage{hyperref}
\hypersetup{
  colorlinks=true,
  linkcolor=blue,
  urlcolor=blue,
  citecolor=blue
}

\makeatletter
\renewcommand{\bibfont}{\fontsize{9}{10}\selectfont
  \@clubpenalty\clubpenalty}
\makeatother

\newcommand{\avg}[1]{\left\langle #1\right\rangle}

\newsavebox{\panelbox}

\begin{document}

\title{Polarization-Driven Crossover of Spin-Transfer Statistics in the
Infinite-\texorpdfstring{$U$}{U} Hubbard Chain}

\author{C\u{a}t\u{a}lin Pa\c{s}cu Moca}
\email{mocap@uoradea.ro}
\affiliation{Department of Physics, University of Oradea, 410087 Oradea, Romania}
\affiliation{Department of Theoretical Physics, Institute of Physics, Budapest University of Technology and Economics, H-1111 Budapest, Hungary}
\affiliation{MTA-BME Lend\"ulet ``Momentum'' Open Quantum Systems Research Group, Budapest University of Technology and Economics, H-1111 Budapest, Hungary}
\author{Ovidiu I. P\^{a}\c{t}u}
\affiliation{Institute for Space Sciences, Bucharest-M\u{a}gurele, R 077125, Romania}
\author{Bal\'azs D\'ora}
\affiliation{Department of Theoretical Physics, Institute of Physics, Budapest University of Technology and Economics, H-1111 Budapest, Hungary}
\affiliation{MTA-BME Lend\"ulet ``Momentum'' Open Quantum Systems Research Group, Budapest University of Technology and Economics, H-1111 Budapest, Hungary}

\date{\today}

\begin{abstract}
We focus on the full counting statistics of a magnetic domain wall with 
polarization $p$ in the infinite-$U$ Hubbard chain at infinite temperature.
Particles cannot pass one another, so the charge current fixes how many spin
labels cross the central cut. A balanced spin string gives the non-Gaussian
M-Wright law for the spins on the $t^{1/4}$ scale  while a fully polarized wall folds the Gaussian
charge current into a half-normal law for the spins  on the $t^{1/2}$ scale.  We derive the
exact crossover density, controlled by $p\,t^{1/4}$, and confirm it
with determinant calculations.  Any finite polarisation  eventually
removes the spin M-Wright statistics, while the charge fluctuations stay Gaussian.
\end{abstract}

\maketitle

\paragraph{Introduction.---}

The Hubbard model describes the competition between hopping and local
repulsion~\cite{Hubbard1963,Gutzwiller1963,Kanamori1963}.  In one dimension,
its equilibrium spectrum separates into charge and spin degrees of
freedom~\cite{LiebWu1968,Takahashi1972,Essler2005}.  At infinite repulsion,
double occupation is forbidden and neighboring particles cannot exchange
their order.  The particle coordinates consequently evolve as free spinless
fermions, while the ordered spin sequence is conserved and carried by those
coordinates~\cite{OgataShiba1990,Penc1996,IPA98,ZVR18,ZVR19,GamayunQuinnBidzhievZvonarev2024}.  
This hierarchy of fast charge
motion and slow spin dynamics also underlies the spin-incoherent
Luttinger-liquid regime~\cite{CheianovZvonarev2004,FieteBalents2004,
Matveev2004,Fiete2007}.

The conserved particle order is the quantum counterpart of single-file
dynamics, where excluded passage produces subdiffusive tagged-particle
motion~\cite{Harris1965,Arratia1983,Wei2000,Kollmann2003}.

Nonequilibrium quenches reveal consequences of this constraint that are not
visible in the equilibrium spectrum.  Domain-wall protocols connect
conservation laws to propagating fronts and integrated-current
statistics~\cite{Antal1999,LancasterMitra2010,EislerRacz2013,Viti2016,
ColluraDeLucaViti2018,DerridaGerschenfeld2009,ImamuraMallickSasamoto2017,
Krapivsky2014}.  In interacting integrable systems their average
large-scale evolution is described by generalized
hydrodynamics~\cite{Bertini2016,CastroAlvaredo2016,DoyonYoshimura2017}, but
fluctuations around that evolution can remain diffusive, become
superdiffusive, or acquire non-Gaussian distributions when the ballistic
current vanishes~\cite{Ljubotina2017,Ilievski2018,GopalakrishnanVasseur2019,
DeNardis2019}.  Full counting statistics (FCS) is therefore needed to
distinguish transport processes that have the same mean current or spreading
exponent~\cite{LevitovLeeLesovik1996,AbanovIvanov2008,
IvanovAbanov2013,EspositoHarbolaMukamel2009}.  Such questions are also relevant to cold-atom realizations of
charge and spin transport in the Fermi-Hubbard
model~\cite{Brown2019,Nichols2019}.

\begin{figure*}[t]
\centering
\includegraphics[width=0.90\textwidth]{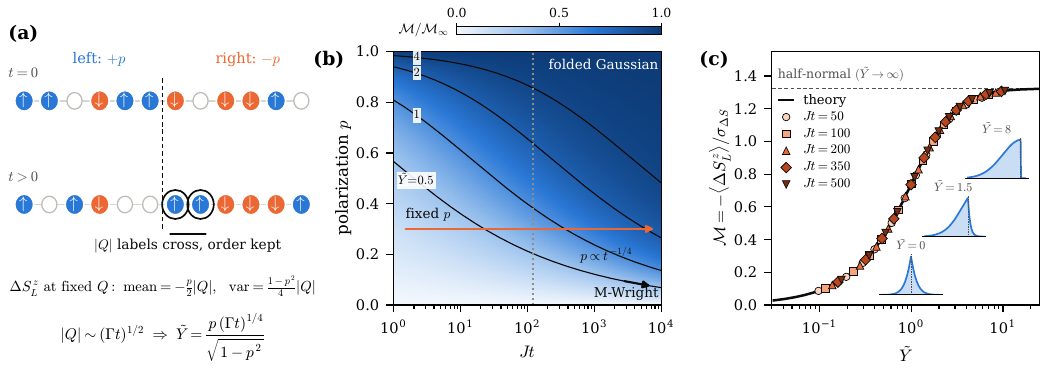}
\caption{Mechanism and scaling of the spin-FCS crossover.
(a) Spin domain-wall quench at $U=\infty$.  Particles cannot pass, so a charge
transfer $Q$ moves exactly $|Q|$ spin labels across the cut in their original
order.  At fixed $Q$, $\Delta S_L^z$ has mean $-p|Q|/2$ and variance
$(1-p^2)|Q|/4$; since $|Q|\sim(\Gamma t)^{1/2}$, the competition is controlled
by $\tilde Y=p(\Gamma t)^{1/4}/\sqrt{1-p^2}$.
(b) Drift-to-noise ratio $\mathcal M=-\avg{\Delta S_L^z}/\sigma_{\Delta S}$,
normalized by its fully polarized value
$\mathcal M_\infty=[2/(\pi-2)]^{1/2}$, in the $(Jt,p)$ plane for $n=2/3$.
Black lines are contours of $\tilde Y=0.5$, $1$, $2$, and $4$.  At fixed $p$
(orange arrow) the spin statistics always end in the folded-Gaussian regime;
the M-Wright regime survives only for $p\propto t^{-1/4}$.  The dashed line
marks $Jt=120$, the time quoted as experimentally accessible in
Ref.~\cite{FujimotoSasamoto2026}.
(c) $\mathcal M$ versus $\tilde Y$ from the Klich determinant ($L=1200$,
$50\le Jt\le500$, $0.05\le p\le0.95$).  The line is
Eq.~\eqref{eq:drift-noise}, which follows from
Eq.~\eqref{eq:spin-charge-composition}
and depends only on the first two moments of $|Q|$; the full distribution is
tested in Fig.~\ref{fig:crossover-panels}.  Insets: $\mathcal P_{\tilde Y}(X)$
for $\tilde Y=0$, $1.5$, and $8$.}
\label{fig:sketch-outcome}
\end{figure*}
For a homogeneous charge density and a balanced random spin sequence, the
charge transferred across a cut has an asymptotically Gaussian typical
distribution with width $t^{1/2}$.  Conditional on $|Q|$ transferred
particles, the spin current is instead a zero-mean sum of $|Q|$ spin labels
with width $\sqrt{|Q|}$.  Their composition produces the slower $t^{1/4}$
spin scale and the non-Gaussian M-Wright distribution.  This current law was
first found in a deterministic interacting automaton~\cite{Krajnik2022} and
was later connected to dynamical criticality in integrable spin
chains~\cite{Krajnik2024}.  Its microscopic origin in the infinite-$U$
Hubbard chain was derived in Ref.~\cite{FujimotoSasamoto2026}, and the
spin--charge subordination construction was extended to the $SU(N)$ model in
Ref.~\cite{MocaPatuZarandDora2026}.

These results identify the balanced endpoint but leave open its stability to
a bias in the spin string.  In the charged hard-core automaton, a
homogeneous charge bias restores Gaussian current
fluctuations~\cite{Krajnik2022}.  In the present language this is a uniform
spin bias, for which the directed spin transfer is proportional to $Q$.  The
domain wall considered here reverses the bias across the cut, so the directed
part is proportional to $|Q|$ and the limiting law is one-sided.  We address this question using a homogeneous
filling $n$ and no charge bias, with opposite mean spin polarizations $+p$ and
$-p$ on the two sides of the cut [Fig.~\ref{fig:sketch-outcome}(a)].  At
$p=0$, the transported labels form a balanced random string.  At $p=1$, the
domains are fully polarized and particle-order conservation gives
$\Delta S_L^z=-|Q|/2$, so the Gaussian charge current is folded into a
one-sided spin distribution on the $t^{1/2}$ scale.

Our main result is the scaling theory connecting these endpoints
[Fig.~\ref{fig:sketch-outcome}(b),(c)].  At fixed $|Q|$, polarization produces a
directed contribution of order $p|Q|$, competing with random fluctuations of
order $\sqrt{|Q|}$.  Since $|Q|\sim t^{1/2}$, the competition is governed by
$Y=p(\Gamma t)^{1/4}$, where $\Gamma$ is the charge-noise amplitude.  Fixed
$Y$ defines a family of asymmetric distributions that begins with the
M-Wright law at $Y=0$ and approaches the folded-Gaussian limit as $Y$
increases.  Therefore every fixed $p>0$ eventually leaves the M-Wright
regime: the limits $p\to0$ and $t\to\infty$ do not commute.  The
drift-to-noise ratio of the spin transfer tracks this crossover and is mapped
in Fig.~\ref{fig:sketch-outcome}(b).  We derive the
crossover from spin--charge subordination and verify the full distribution
with free-fermion determinant calculations.

\paragraph{Model and quench.---}\label{sec:hamiltonian-quench}
At $U=\infty$ the Hubbard Hamiltonian projected onto the subspace without
double occupation is
\begin{equation}
H=-J\sum_{j,\sigma}\mathcal P
\left(c_{j+1,\sigma}^\dagger c_{j,\sigma}+\mathrm{H.c.}\right)
\mathcal P,
\label{eq:H}
\end{equation}
with $\mathcal P=\prod_j(1-n_{j\uparrow}n_{j\downarrow})$.  We prepare the
site-factorized mixed state
\begin{align}
\rho_{j,\eta}(p)&=(1-n)|0\rangle\langle 0|
+\frac{n}{2}(1+\eta p)|\!\uparrow\rangle\langle\uparrow\!|
\nonumber\\
&\quad+\frac{n}{2}(1-\eta p)|\!\downarrow\rangle\langle\downarrow\!|,
\label{eq:initial-state}
\end{align}
where $\eta=+1$ on the left, $\eta=-1$ on the right, and $0\leq p\leq1$.
Equation~\eqref{eq:initial-state} is the infinite-temperature maximum-entropy
ensemble (the limit $\beta\to0$ at fixed $\beta\mu$ and $\beta h$) in the no-double-occupancy Hilbert space at fixed average filling
and prescribed local polarization.  Charge occupations are independent
Bernoulli variables, while occupied sites carry independently sampled spin
labels. 

The filling $n$ is uniform, so the initial inhomogeneity resides only
in the spin labels.  Let $Q(t)=N_L(t)-N_L(0)$ be the charge transferred across
the central cut.  Since particles cannot pass, a realization with $Q=q$
transports exactly $|q|$ labels from one of the two spin strings.  Both
transfer directions lower the left magnetization on average, and hence
\begin{align}
\avg{\Delta S_L^z|Q=q}&=-\frac{p}{2}|q|,\nonumber\\
\operatorname{Var}(\Delta S_L^z|Q=q)&=\frac{1-p^2}{4}|q|.
\label{eq:conditional}
\end{align}
Both moments follow from the spin--charge composition law derived next.

\paragraph{Spin--charge subordination.---}
The no-passing constraint implies an exact composition law between charge and
spin full counting statistics.  Let
$g_p(\lambda)=\frac{1+p}{2}e^{-i\lambda/2}+\frac{1-p}{2}e^{i\lambda/2}$ be the
characteristic function of one transported spin label.  Because particle rank
is conserved, a trajectory with $Q=q$ transports exactly $|q|$ consecutive
labels through the cut, and therefore
\begin{equation}
\chi_S(\lambda,t)=\sum_{q\in\mathbb Z}P_Q(q,t)
\left[g_p(\lambda)\right]^{|q|}.
\label{eq:spin-charge-composition}
\end{equation}
Equation~\eqref{eq:spin-charge-composition} is the $SU(2)$ spin--charge
subordination law~\cite{MocaPatuZarandDora2026}.  Charge dynamics fixes the
random clock $|Q|$, while the initial spin string fixes the statistics of each
increment through $g_p$.  In the balanced limit,
$g_0(\lambda)=\cos\!\left(\frac{\lambda}{2}\right)$, whereas for the fully
polarized wall $g_1(\lambda)=e^{-i\lambda/2}$ and
Eq.~\eqref{eq:spin-charge-composition} collapses to the trajectory-wise
identity $\Delta S_L^z=-|Q|/2$.  The conditional mean and variance in
Eq.~\eqref{eq:conditional} follow from the first two derivatives of $g_p$.

\paragraph{Balanced spin string.---}
At $p=0$, subordination directly produces the anomalous spin scale.  For fixed
$Q=q$, each transported label contributes $\pm1/2$ with equal probability, so
the conditional characteristic function is
\begin{equation}
\chi_{S|q}(\lambda)=
\left[\cos\!\left(\frac{\lambda}{2}\right)\right]^{|q|}.
\label{eq:conditional-balanced-characteristic}
\end{equation}
For the homogeneous state used here, the typical charge
transfer is diffusive,
\begin{equation}
\kappa_2^{\mathrm C}(t)=\operatorname{Var}Q(t)\simeq \Gamma t,
\qquad
\Gamma=\frac{4J}{\pi}n(1-n).
\label{eq:charge-variance}
\end{equation}
Hence $|Q|=O(t^{1/2})$, whereas the conditional spin width is only
$O(\sqrt{|Q|})=O(t^{1/4})$.  
The explicit expression for $\Gamma$, in Eq.~\eqref{eq:charge-variance},
is specific to the Bernoulli charge state in
Eq.~\eqref{eq:initial-state} associated to an infinite-temperature ensemble.
Expanding
Eq.~\eqref{eq:conditional-balanced-characteristic} on this scale and averaging
over the half-normal law of $|Q|$ gives~\cite{Krajnik2022,KVZ22,GMVK24a,FujimotoSasamoto2026,MocaPatuZarandDora2026}
\begin{equation}
P_{\mathrm{MW}}(\mathcal J;\sigma)=
\int_0^\infty \frac{d\zeta}{\pi\sigma\sqrt{\zeta}}
\exp\!\left[
-\frac{\zeta^2}{2\sigma^2}
-\frac{\mathcal J^2}{2\zeta}
\right],
\label{eq:m-wright}
\end{equation}
for $\mathcal J=\Delta S_L^z/t^{1/4}$, with $\sigma$ fixed by $\Gamma$ and the
variance of one spin label~\cite{Mainardi2010}%
, $\sigma=\sqrt{\Gamma}/4$.  For $n=1/2$ and the normalization
$s_j=n_{j\uparrow}-n_{j\downarrow}$ used in Ref.~\cite{FujimotoSasamoto2026},
this gives $\sigma=1/\sqrt{\pi}$, the value found there.  The M-Wright law therefore
does not require anomalous charge motion.  It comes from evaluating an
unbiased spin sum at the fluctuating number of charges, and this second stochastic
layer survives in the scaling limit.
\begin{figure*}[t]
\centering
\includegraphics[width=0.9\textwidth]{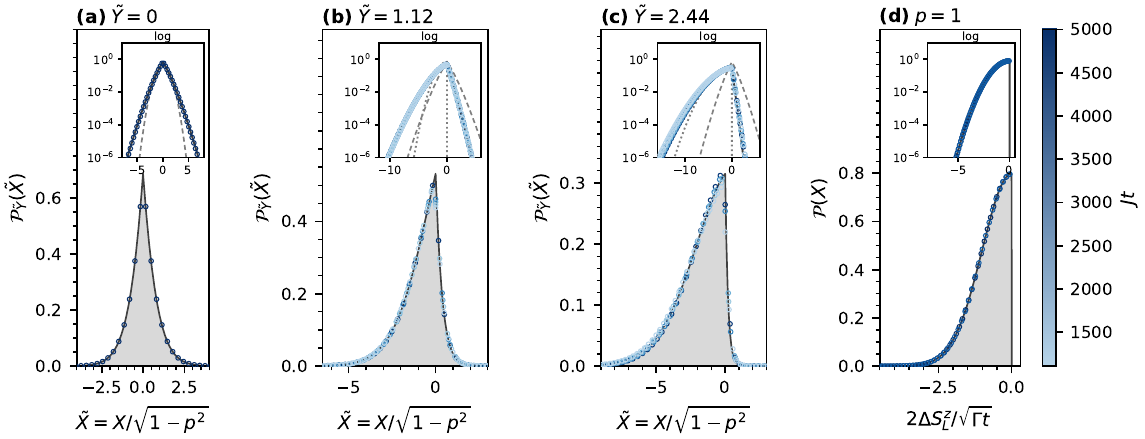}
\caption{Spin-transfer FCS for $n=2/3$, $J=1$, and $L=10000$.
The panels show  $Y=0, 1.094, 2.188$, and the fully polarized limit
[(a)--(d)].  In the two intermediate panels
(b) and (c), symbols denote different
$(p,t)$ pairs with the same $Y$ ($1100\lesssim Jt\le5000$), plotted
against $\tilde X=X/\sqrt{1-p^2}$; solid curves
show the crossover density $\mathcal P_{\tilde Y}$,
Eqs.~\eqref{eq:crossover} and~\eqref{eq:exact-rescaling}, evaluated at
the mean $\tilde Y$ of each group ($\tilde Y=1.12$ and $2.44$; within a group
$\tilde Y$ varies by about $\pm1\%$ in (b) and $\pm5\%$ in (c)).  In (d) the
abscissa is $2\Delta S_L^z/\sqrt{\Gamma t}$ and the ordinate is its density,
which has the half-normal form of Eq.~\eqref{eq:polarized-spin}.  Insets: the same
data on a logarithmic scale, compared with the Gaussian of equal variance in
(a), and with the M-Wright (dashed) and folded-Gaussian (dotted) limits in (b)
and (c).}
\label{fig:crossover-panels}
\end{figure*}
\begin{figure}[!htb]
\centering
\includegraphics[width=\columnwidth]{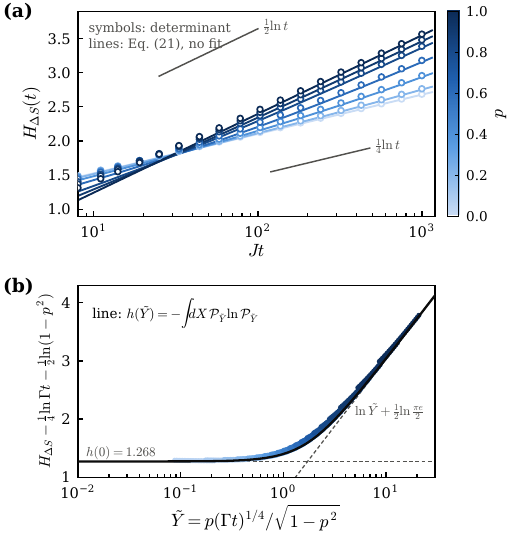}
\caption{Spin-transfer entropy from the Klich determinant ($L=2400$,
$n=2/3$).  (a) $H_{\Delta S}$ versus $Jt$ for $p=0$, $0.2$, $0.4$, $0.6$,
$0.8$, $0.9$, and $1$ (light to dark).  Symbols: determinant data; lines:
Eq.~\eqref{eq:entropy-scaling}, with no fitted parameter (for $p=1$, the
asymptote $\frac12\ln(\pi e\Gamma t/2)$ of $H_Q-\ln2$).  The guide lines indicate the slopes $\frac14\ln t$ and
$\frac12\ln t$.  (b) $H_{\Delta S}-\frac14\ln(\Gamma t)-\frac12\ln(1-p^2)$
versus $\tilde Y$ for $0.05\le p\le0.98$ and $Jt\ge30$.  The line is
$h(\tilde Y)$; dashed lines show its limits $h(0)=1.268$ and
$\ln\tilde Y+\frac12\ln(\pi e/2)$.}
\label{fig:polarization-entropies}
\end{figure}

\paragraph{Fully polarized spin wall.---}
At $p=1$ the conditional variance in Eq.~\eqref{eq:conditional} vanishes, so
the spin FCS is obtained by folding the charge FCS about the origin.  In the
projected charge sector, the two-measurement characteristic function is the
Klich determinant for free spinless fermions~\cite{Klich2003,
IvanovLeeLevitov1997,KlichLevitov2009,KlichLevitovAIP2009,Song2011,
Calabrese2011},
\begin{equation}
\chi_Q(\lambda,t)=
\det\!\left[1-C+C e^{-i\lambda P_L}e^{i\lambda P_L(t)}\right],
\label{eq:klich}
\end{equation}
where $C$ is the initial charge correlator and $P_L$ projects onto the left
half.%
\ For the state~\eqref{eq:initial-state}, $C_{ij}=n\,\delta_{ij}$, so
$\chi_Q$ does not depend on $p$.  Fourier transformation gives $P_Q(q,t)$, whose typical long-time form is
\begin{equation}
P_Q(q,t)\simeq
\frac{1}{\sqrt{2\pi\Gamma t}}
\exp\!\left(-\frac{q^2}{2\Gamma t}\right).
\label{eq:charge-gaussian}
\end{equation}
Beyond typical fluctuations, the determinant gives the full charge
cumulant generating function,
\begin{equation}
\ln\chi_Q(\lambda,t)\simeq\frac{2Jt}{\pi}
\ln\!\left[1-2n(1-n)(1-\cos\lambda)\right],
\label{eq:charge-cgf}
\end{equation}
which has the Levitov--Lesovik form for two reservoirs at equal
filling~\cite{LevitovLeeLesovik1996}.  We checked Eq.~\eqref{eq:charge-cgf}
against Eq.~\eqref{eq:klich} for $L=1200$ and $Jt\le300$; the difference stays
of order one while $\ln\chi_Q$ grows linearly in $t$.  Its second cumulant
reproduces Eq.~\eqref{eq:charge-variance}.
The map implied by Eq.~\eqref{eq:spin-charge-composition} at $p=1$ then gives
\begin{equation}
P_{\mathrm{pol}}(s,t)\simeq
\sqrt{\frac{8}{\pi\Gamma t}}
\exp\!\left(-\frac{2s^2}{\Gamma t}\right),
\qquad s\leq0
\label{eq:polarized-spin}
\end{equation}
and zero for $s>0$.
The fully polarized wall therefore transfers spin on the $t^{1/2}$ scale and
has a one-sided folded-Gaussian distribution.  Its first two cumulants,
$\avg{\Delta S_L^z}\simeq-\sqrt{\Gamma t/(2\pi)}$ and
$\operatorname{Var}(\Delta S_L^z)\simeq\Gamma t(1-2/\pi)/4$, are fixed by the
charge noise alone.

\paragraph{Polarization-controlled crossover.---}
For $0<p<1$, the exact subordination law remains valid, but each transported
label now has a nonzero mean.  Its conditional characteristic function is
\begin{equation}
 \chi_{S|q}(\lambda)=
 \left[\cos\!\left(\frac{\lambda}{2}\right)
 -ip\sin\!\left(\frac{\lambda}{2}\right)\right]^{|q|}.
 \label{eq:conditional-polarized-characteristic}
\end{equation}
The directed contribution $p|Q|$ competes with fluctuations of order
$\sqrt{|Q|}$.  This competition is measured by the drift-to-noise ratio
$\mathcal M=-\avg{\Delta S_L^z}/\sigma_{\Delta S}$.
Equation~\eqref{eq:conditional} gives it exactly for any charge FCS,
$\mathcal M=p\avg{|Q|}/[(1-p^2)\avg{|Q|}+p^2\operatorname{Var}|Q|]^{1/2}$.
With the Gaussian law~\eqref{eq:charge-gaussian}, $\avg{|Q|}=\mu(\Gamma t)^{1/2}$
and $\operatorname{Var}|Q|=(1-\mu^2)\Gamma t$, so that
\begin{equation}
\mathcal M=\frac{\mu\tilde Y}{\sqrt{\mu+(1-\mu^2)\tilde Y^2}},
\qquad
\tilde Y=\frac{p\,(\Gamma t)^{1/4}}{\sqrt{1-p^2}},
\qquad \mu=\sqrt{2/\pi}.
\label{eq:drift-noise}
\end{equation}
The ratio depends on $p$ and $t$ only through $\tilde Y$.  It grows as
$(2/\pi)^{1/4}\tilde Y$ in the M-Wright regime and saturates at the
half-normal value $\mathcal M_\infty=[2/(\pi-2)]^{1/2}$; half saturation occurs
at $\tilde Y\approx0.86$.  Lines of constant $\tilde Y$ in the $(Jt,p)$ plane
[Fig.~\ref{fig:sketch-outcome}(b)] therefore separate the two regimes.  For
$n=2/3$, a wall with $p=0.5$ reaches half saturation at $Jt\approx17$,
$p=0.3$ at $Jt\approx190$, and $p=0.1$ only at $Jt\approx1.9\times10^4$.
Because $\mathcal M$ needs only the first two moments of $\Delta S_L^z$, it is
the most direct experimental diagnostic of the crossover;
Fig.~\ref{fig:sketch-outcome}(c) confirms Eq.~\eqref{eq:drift-noise} with
determinant data.  Below we show that the full distribution, not only its
first two moments, depends on $\tilde Y$ alone.  For $p\ll1$, $\tilde Y$
reduces to 
\begin{equation}
Y=p\,(\Gamma t)^{1/4}.
\label{eq:Y}
\end{equation}
We therefore introduce
\begin{equation}
R=\frac{|Q|}{\sqrt{\Gamma t}},
\qquad
X=\frac{2\Delta S_L^z}{(\Gamma t)^{1/4}}.
\label{eq:scaled-variables}
\end{equation}
At fixed $R=r$, the conditional central-limit theorem makes $X$ asymptotically
Gaussian with mean $-Yr$ and variance $(1-p^2)r$.  Averaging over the
half-normal law of $R$ gives the finite-$p$ typical-fluctuation density
\begin{equation}
\mathcal P_{Y,p}(X)=
\int_0^\infty \frac{dr}{\pi\sqrt{(1-p^2)r}}
\exp\!\left[
-\frac{r^2}{2}
-\frac{(X+Yr)^2}{2(1-p^2)r}
\right].
\label{eq:finite-p-crossover}
\end{equation}
The universal one-parameter crossover follows in the double-scaling limit
$t\to\infty$ and $p\to0$ at fixed $Y$:
\begin{equation}
\mathcal P_Y(X)=
\int_0^\infty \frac{dr}{\pi\sqrt{r}}
\exp\!\left[
-\frac{r^2}{2}
-\frac{(X+Yr)^2}{2r}
\right].
\label{eq:crossover}
\end{equation}
At $Y=0$, this density reduces to the symmetric M-Wright law.
Its characteristic function can be written as a Mittag-Leffler function~\cite{Gorenflo2014,Podlubny1999} of
order $1/2$,
\begin{align}
\widehat{\mathcal P}_Y(k)
&=E_{1/2}\!\left(-\frac{c}{\sqrt2}\right)=\exp\!\left(\frac{c^2}{2}\right)
\operatorname{erfc}\!\left(\frac{c}{\sqrt{2}}\right),
\nonumber\\
c&=\frac{k^2}{2}+ikY,
\label{eq:characteristic}
\end{align}
which gives
$\avg{X}=-Y\sqrt{2/\pi}$ and
$\operatorname{Var}X=\sqrt{2/\pi}+Y^2(1-2/\pi)$.  For $Y\gg1$, $-X/Y$
approaches the standard half-normal variable.  Thus every fixed $p>0$ reaches
the folded-Gaussian regime at sufficiently late times.  The M-Wright
distribution survives asymptotically only if $p$ vanishes on the scale
$t^{-1/4}$, making the noncommutativity of the limits explicit.

The double-scaling limit is not needed for the shape of the distribution.
Substituting $X=\sqrt{1-p^2}\,\tilde X$ in Eq.~\eqref{eq:finite-p-crossover}
shows that, for any fixed $p<1$,
\begin{equation}
\mathcal P_{Y,p}(X)=\frac{1}{\sqrt{1-p^2}}\,
\mathcal P_{\tilde Y}\!\left(\frac{X}{\sqrt{1-p^2}}\right),
\qquad
\tilde Y=\frac{Y}{\sqrt{1-p^2}}.
\label{eq:exact-rescaling}
\end{equation}
The typical spin FCS therefore lies on the one-parameter family
$\mathcal P_{\tilde Y}$ at every polarization, with the same variable
$\tilde Y$ that controls $\mathcal M$ in Eq.~\eqref{eq:drift-noise}, and the fully polarized wall is
its endpoint $\tilde Y\to\infty$.  At finite $p$ the mean is unchanged,
$\avg{X}=-Y\sqrt{2/\pi}$, while
$\operatorname{Var}X=(1-p^2)\sqrt{2/\pi}+Y^2(1-2/\pi)$.


\paragraph{General spin profile.---}
The same argument applies to unequal polarizations $p_L$ and $p_R$.  For
$Q>0$ the transported labels come from the right string, and for $Q<0$ from
the left one.  With $Y_{L,R}=p_{L,R}(\Gamma t)^{1/4}$,
\begin{equation}
\mathcal P(X)=\tfrac12\left[\mathcal P_{Y_L,p_L}(X)
+\mathcal P_{-Y_R,p_R}(X)\right].
\label{eq:general-profile}
\end{equation}
The wall studied here, $p_L=-p_R=p$, gives $\mathcal P_{Y,p}$.  For a uniform
polarization, $p_L=p_R$, the two branches populate opposite signs of $X$, and
for $Y\gg1$ the distribution tends to a Gaussian of width proportional to
$p\,t^{1/2}$, consistent with Ref.~\cite{Krajnik2022}.  A one-sided law
requires $p_Lp_R<0$.

Because Eq.~\eqref{eq:spin-charge-composition} is exact, it also fixes the
ballistic tails: by the contraction principle, the rate function of $\Delta S_L^z=\varsigma t$ is
$I_S(\varsigma)=\min_{|\rho|\ge2|\varsigma|}[I_Q(\rho)+|\rho|\,I_p(\varsigma/|\rho|)]$,
with $I_Q$ the charge rate function and $I_p$ the Cram\'er function of one
spin label.

Fig.~\ref{fig:crossover-panels} tests the full distribution rather than only
its first two moments.  For $n=2/3$ and $J=1$, $\Gamma^{1/4}=0.729$, and the
first three panels use $pt^{1/4}=0$, $1.5$, and $3$ ($Y=0$, $1.094$, and
$2.188$); the fourth shows the fully polarized wall.  Data for different
$(p,t)$ at the same $Y$ collapse, after the rescaling
$\tilde X=X/\sqrt{1-p^2}$ of Eq.~\eqref{eq:exact-rescaling}, onto
$\mathcal P_{\tilde Y}$ of Eq.~\eqref{eq:crossover}
evaluated at the mean $\tilde Y$ of each group, $1.12$ and $2.44$, without any
fitted parameter.  The physical picture is a competition between two sources
of spin transfer.  The charges crossing the cut carry spin labels whose
average, set by $p$, produces a directed spin current, while the randomness
of the labels produces spin noise.  At $Y=0$ only the noise is present, and
its strength is itself random because it is set by the fluctuating number of
transported charges; rare, large charge transfers then generate the heavy,
non-Gaussian tails of the M-Wright law, clearly visible in the logarithmic
inset.  As $Y$ grows the directed part takes over: weight moves toward
negative spin transfer, the opposite tail is suppressed, and the distribution
approaches the one-sided law of the fully polarized wall, which is simply
the charge FCS folded about the origin.  The insets show that the intermediate panels are a
genuine mixture of the two mechanisms, lying between the M-Wright and
folded-Gaussian limits.  Since the spin distributions are built from the
exact determinant $P_Q(q,t)$ and Eq.~\eqref{eq:spin-charge-composition}, the
agreement confirms that the asymptotic theory captures the typical
fluctuations already at accessible times, while the ballistic tails follow from the contraction formula
given above.

\paragraph{Transfer entropies.---}

The transfer entropies provide a complementary measure of the crossover.
Since polarization changes only the spin labels, the charge entropy is
independent of $p$ and follows the
Gaussian asymptote $H_Q(t)\simeq \frac12\ln[8eJn(1-n)t]$.  The spin entropy,
however, reflects the spin FCS: for $p=0$, the M-Wright
width $O(t^{1/4})$ gives $H_{\Delta S}(t)\simeq \frac14\ln t+C_{\mathrm{MW}}$,
whereas for $p=1$ Eq.~\eqref{eq:spin-charge-composition} reduces to
$\Delta S_L^z=-|Q|/2$, which yields
$H_{\Delta S}(t)\simeq H_Q(t)-\ln2$.  Fig.~\ref{fig:polarization-entropies}
shows that intermediate polarizations interpolate between these limits.
Both limits are special cases of one scaling form.  Since
$\Delta S_L^z$ takes values on a grid of spacing $1/2$, on which $X$ has
spacing $(\Gamma t)^{-1/4}$, Eq.~\eqref{eq:exact-rescaling} gives
\begin{equation}
H_{\Delta S}(t)\simeq\tfrac14\ln(\Gamma t)+h(\tilde Y)
+\tfrac12\ln(1-p^2),
\label{eq:entropy-scaling}
\end{equation}
where $h(Y)=-\int dX\,\mathcal P_Y\ln\mathcal P_Y$.  Numerically
$h(0)=1.268$, so $C_{\mathrm{MW}}=\frac14\ln\Gamma+1.268$, and
$h(Y)\simeq\ln Y+\frac12\ln(\pi e/2)$ for $Y\gg1$, which reproduces
$H_Q-\ln2$ at $p=1$.   The
entropy crossover is again dynamical: at any fixed $p>0$, the large-time growth
ultimately crosses over to the $\frac12\ln t$ folded-Gaussian asymptote once
$Y=p\,(\Gamma t)^{1/4}$ becomes large, while the $p\to0$ limit preserves the
slower $\frac14\ln t$ behavior over a parametrically longer window.

\paragraph{Experimental relevance.---}
Cold-atom experiments already resolve charge and spin transport in the
Fermi-Hubbard model~\cite{Brown2019,Nichols2019}.  Quantum-gas microscopes
provide site-resolved spin and density readout~\cite{Parsons2016,Boll2016},
have exposed squeezed-space spin correlations in doped Hubbard
chains~\cite{Hilker2017}, and have tracked spin-charge separation in real
time~\cite{Vijayan2020}.  A direct test of the present
prediction would prepare a homogeneous density with opposite spin biases on
the two halves and reconstruct $P_{\Delta S}(s,t)$ from repeated spin-resolved
measurements of the left half.  The decisive signatures are collapse at fixed
$\tilde Y=p(\Gamma t)^{1/4}/\sqrt{1-p^2}$ and the change of the spin-entropy slope from
$\frac14\ln t$ toward $\frac12\ln t$, while the charge distribution remains
unchanged.  At large but finite $U$, this regime must be reached before
superexchange changes the particle-ordered spin sequence.
It is claimed that times up to
$t=120\,\hbar/J$ are accessible in current
experiments~\cite{FujimotoSasamoto2026}.  At $n=2/3$ and $Jt=120$,
$(\Gamma t)^{1/4}=2.4$, so the whole crossover is covered by $0\le p\le1$;
for $p=0.9$, Eq.~\eqref{eq:exact-rescaling} already gives $\tilde Y\approx5$.
Because particle order is conserved, $\Delta S_L^z$ can be read from a single
spin- and site-resolved snapshot when the initial particle number of the left
half is known: the transported labels are those whose rank lies between
$N_L(0)$ and $N_L(t)$.

\paragraph{Conclusion.---}
The exact spin--charge composition law identifies polarization as a relevant
perturbation of M-Wright spin transport.  The charge sector supplies the
random number $|Q|$ of transported labels, while their polarization determines
whether the spin increments add randomly or coherently.  A balanced string
therefore produces the $t^{1/4}$ M-Wright law, whereas a fully polarized wall
folds the same Gaussian charge current into a $t^{1/2}$ half-normal law.

Partial polarization connects these endpoints through
$Y=p\,(\Gamma t)^{1/4}$ and the asymptotic density $\mathcal P_Y$, and
Eq.~\eqref{eq:exact-rescaling} places every fixed $p<1$ on the same family.  Determinant
data for different $(p,t)$ collapse at fixed $\tilde Y$, demonstrating that $\tilde Y$,
rather than $p$ or $t$ separately, controls the typical spin FCS.  An
arbitrarily small fixed polarization ultimately produces folded-Gaussian
statistics; M-Wright statistics persists only when $p$ vanishes on the scale
$t^{-1/4}$.  The spin--charge composition law
is not restricted to the infinite-temperature ensemble.  
The crossover density remains valid for other
initial states whenever $Q$ has zero-mean Gaussian fluctuations with
$\operatorname{Var}Q\simeq\Gamma t$ and the transported spin labels are
independent.  Otherwise the appropriate charge FCS must be retained in the
exact composition law.  Our scaling theory applies to typical fluctuations
in the no-passing regime; finite-time lattice corrections and the later superexchange dynamics at finite $U$ remain outside its
scope, while the ballistic tails follow from Eq.~\eqref{eq:spin-charge-composition}.

\begin{acknowledgments}
This work was supported by the National Research, Development and Innovation Office -- NKFIH Project No.~K142179, and by grants of the Ministry of Research, Innovation and Digitization, CNCS/CCCDI-UEFISCDI, under project numbers PN-IV-P1-PCE-2023-0159 and PN-IV-P1-PCE-2023-0987. This work was also supported by the HUN-REN Hungarian Research Network through the Supported Research Groups Programme, HUN-REN-BME-BCE Quantum Technology Research Group (TKCS-2024/34). O.I.P. acknowledges financial support from Grant No.~30N/2023, provided through the National Core Program of the Romanian Ministry of Research, Innovation, and Digitization. We acknowledge the Digital Government Development and Project Management Ltd. for access to the Komondor HPC facility, and the computing infrastructure of the University of Oradea and IOSIN-PACTES at the Institute of Space Science -- INFLPR Subsidiary, Bucharest-M\u{a}gurele, Romania.
\end{acknowledgments}

\bibliography{references_v5}

\end{document}